\documentclass[aps,prl,longbibliography,twocolumn,superscriptaddress,nofootinbib]{revtex4-2}

\usepackage{preamble}
\usepackage{graphicx}
\usepackage{float}

\definecolor{darkblue}{rgb}{0,0,.65}
\definecolor{darkgreen}{rgb}{0.3,0.6,0.3}
\definecolor{darkorange}{rgb}{0.85,0.65,0.3}
\definecolor{cyan1}{rgb}{0.0, 0.6, 0.6}

\newcommand{\imk}[1]{\textcolor{blue}{{#1}}}

\newcommand{\DCB}{\Delta_{\rm CB}}

\usepackage{soul}
\usepackage[normalem]{ulem} 

\begin{document}

\title{Ergodic in Fock Space, Frozen in Real Space: NEE phase in a Disorder-Free Model}

\author{Manish Kumar}
\email{manish22@iiserb.ac.in}
\affiliation{Department of Physics, Indian Institute of Science Education and Research, Bhopal, Madhya Pradesh 462066, India}
\author{Vatsana Tiwari}
\email{tiwarivatsana219@gmail.com}
\affiliation{Department of Physics, Indian Institute of Technology Bombay, Mumbai 400076, India}
\author{Ivan M. Khaymovich}
\email{ivan.khaymovich@gmail.com}
\affiliation{Univ. Toulouse, CNRS, Laboratoire de Physique Th{\'e}orique, Toulouse, France}
\author{Auditya Sharma}
 \email{auditya@iiserb.ac.in}
\affiliation{Department of Physics, Indian Institute of Science Education and Research, Bhopal, Madhya Pradesh 462066, India}
\date{\today}

\begin{abstract}
Nonergodic extended (NEE) phases of matter are usually associated with
disorder or quasiperiodicity.  We show that a smooth sublinear onsite
potential $W_j=\lambda j^s$ ($0<s<1$) provides a disorder-free route
to such behavior.  Competition between classical and Bragg turning
points confines single-particle eigenstates to a propagating window
$\DCB\propto L^{D}$, scaling with a non-trivial fractal dimension
$D=1-s$.  Many-body filled eigenstates in the same noninteracting
system become ergodic in Fock space, yet their entanglement obeys a
sub-volume law $S\propto L^{1-s}$.  Nearest-neighbor interactions, in
their turn, produce volume-law entanglement, but are still unable to make the
dynamics ergodic at large enough $s$.  Indeed, quench dynamics from a
domain-wall state reveals a crossover near $s\simeq 1/2$: at small
$s$, the imbalance tends to thermalize, while closer to the linear
Stark-like potential, $s\gtrsim 1/2$, it stays finite far above its
thermal value.  Thus, this system demonstrates the possibility of the
coexistence of Fock-space ergodicity and volume-law entanglement with
nonergodic local dynamics, a behavior directly accessible in cold-atom
experiments.
\end{abstract}

\maketitle
\textit{Introduction.}--- In isolated interacting quantum many-body
systems, generic eigenstates obey the eigenstate thermalization
hypothesis (ETH), and the system thermalizes~\cite{PhysRevA.43.2046,
  PhysRevE.50.888, Deutsch_2018}.  Strong quenched disorder can
prevent this and drive the system into a many-body localized (MBL)
phase, where ETH fails~\cite{MBL_review2, PhysRevX.5.031032,
  RevModPhys.91.021001}.  MBL has been extensively studied in
one-dimensional (1D) systems with random disorder~\cite{MBL_review,
  PhysRevLett.117.040601, FAORO2019167916} and has been observed with
ultracold atoms in incommensurate optical
lattices~\cite{science.aaa7432, science.aaf8834, PhysRevX.7.041047,
  Rispoli2019, science.aau0818}, but random disorder is not necessary
for localization. Localization also occurs in quasiperiodic
systems~\cite{PhysRevB.87.134202, PhysRevLett.115.230401,
  PhysRevB.93.184204, Wang2016}, in tilted lattices, where a linear
potential leads to Wannier-Stark localization and Stark
MBL~\cite{PhysRevLett.122.040606, pnas.1819316116, Morong2021}, and in
systems with a quadratic potential~\cite{PhysRevResearch.2.032039}.
These works show that nonergodic behavior does not need disorder, but
they mostly deal with the phases localized in real space.

Between the ergodic and MBL phases there can be a third kind,
  namely the nonergodic extended (NEE) phase.  Its eigenstates are
neither thermal nor localized; instead, they are fractal and spread
over only a vanishing fraction of the Hilbert
space~\cite{PhysRevLett.115.186601, PhysRevLett.126.080602,
  PhysRevB.107.115155}.  Although it is an interesting concept, the
many-body NEE phase near the ergodic-MBL transition has been claimed
by finite-size studies to disappear in large enough
systems~\cite{PhysRevB.91.081103, PhysRevB.96.104205,
  PhysRevX.7.021013, PhysRevB.97.220201}.  NEE states have also been
found in single-particle (1p) models with quasiperiodic onsite
potentials and quasiperiodic hopping~\cite{Harper_1955, aubry1980, PhysRevB.50.11365,
  PhysRevB.55.12971, Liu_2018, s694-qsxn}, Fibonacci
potentials~\cite{PhysRevB.35.1020, PhysRevB.108.174206}, and
spin-orbit coupling~\cite{PhysRevB.106.L140203}, but all these rely on
disorder or incommensurate structure.  This leaves open whether a
smooth, monotonic potential can also give NEE behavior. Similar
  phenomenology has been reported in models involving aperiodic
  bounded potentials, both in the context of the single-particle
  metal-insulator transition~\cite{PhysRevB.41.5544} and many-body
  localization~\cite{LiTuDasSarma2025}. However, they have centred
  around mobility-edge formation and not on fractal single-particle
  eigenstates.

\begin{figure}[ht!]
    \centering
    \includegraphics[width=0.49\textwidth]{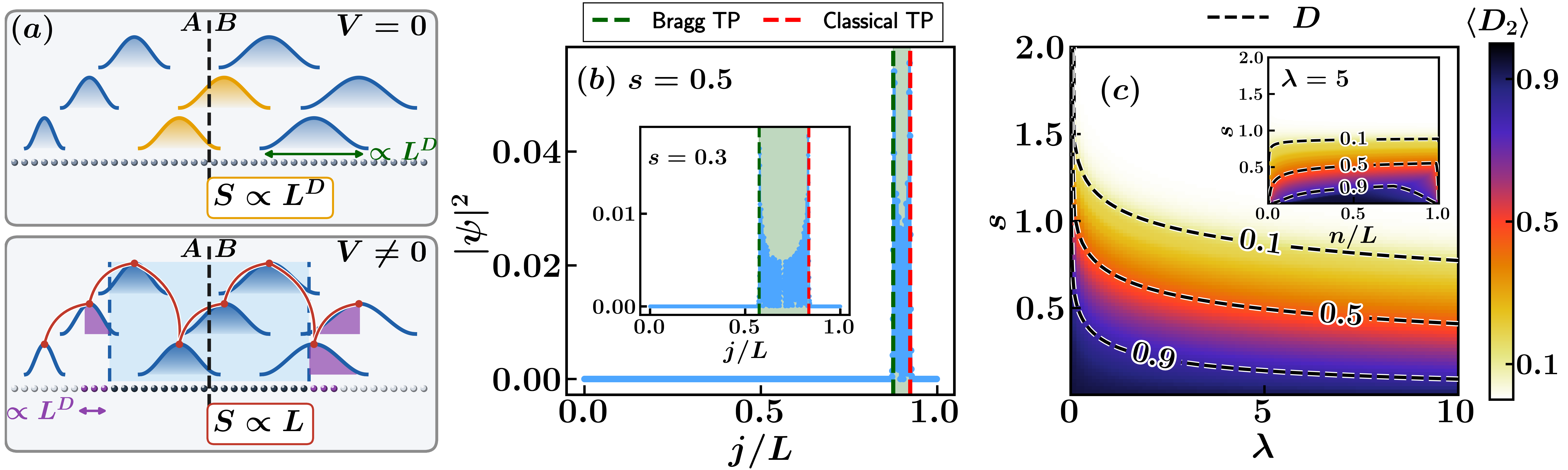}
   \caption{(a) Schematic of the entanglement scaling in the many-body noninteracting (top) and interacting (bottom) cases.
   	(b)~Representative eigenstates for $s=0.5$ (main panel) and
   	$s=0.3$ (inset) at $\lambda=5$,
   	occupying the shaded window between the Bragg $j_b$ (green) and
   	the classical $j_c$ (red) turning points.  (c)~Spectral-averaged
   	fractal dimension $\langle D_2\rangle$ in the $s$--$\lambda$
   	plane. Inset: $D_2(E_n)$ of individual eigenstates across the
   	spectrum at $\lambda=5$, on the same color scale. Dashed lines
   	show the
   	finite-size estimate $D(s,\lambda,L)$, Eq.~\eqref{eq:D2_def}, at
   	the labeled values, averaged over the spectrum in the main panel
   	and evaluated at $E_n$ in the inset. All data for $J=1$,
   	$L=1000$. Since $D$ is
   	evaluated at fixed $L$, it differs from the asymptotic value
   	$1-s$ by a correction of order $1/\ln L$.  }
    \label{single_particle_plot}
\end{figure}

In this Letter, we introduce a 1D tight-binding model subject to an
onsite potential $W_j=\lambda j^s$ ($0<s<1$), with slope decreasing
along the chain. This model supports only NEE single-particle
eigenstates with a tunable fractal dimension $D=1-s$. It is the
smoothness of the potential which confines all the particles between
the semiclassical turning points, and this mechanism does not need any
disorder or incommensurability.  Such a setting gives a way to a
peculiar NEE many-body phase.  Indeed, the many-body filling with
noninteracting fermions converts the system's single-particle
fractality, $D=1-s$, into the many-body Fock-space ergodicity, $D^{\rm
  Fock}=1$, though the entanglement entropy still obeys a sub-volume
law, $S_{V=0} \sim L^{D}$, governed by the single-particle fractal
structure [Fig.~\ref{single_particle_plot}(a) top].  In
contrast, the nearest-neighbor interactions elevate the eigenstate
entanglement to the volume law (red lines in Fig.~\ref{single_particle_plot}(a) bottom).  At the
same time, the quench dynamics still show clear evidence of
nonergodicity.  In particular, a domain-wall initial state (shaded
area in Fig.~\ref{single_particle_plot}(a) bottom) does not relax to the ergodic one at
$s\gtrsim1/2$, but instead keeps the imbalance away from its thermal
value and, thus, violates ETH (violet areas in Fig.~\ref{single_particle_plot}(a) bottom).  This
becomes possible, in particular, due to the monotonicity of the
potential, which avoids many-body resonances.  As a result,
the interacting system looks ergodic from the Fock-space and
entanglement perspectives, but its local dynamics shows NEE behavior.
The overall lesson to learn here is that neither of the two standard
ergodicity measures is enough, on its own, to establish ergodicity.


\textit{Model.}--- We consider an interacting 1D fermionic open chain described by the Hamiltonian
\begin{equation}
	H = -J \sum_{j=1}^{L-1} \left( c_j^\dagger c_{j+1} +
	\mathrm{h.c.} \right) + \sum_{j=1}^{L} W_j n_j +
	V \sum_{j=1}^{L-1} n_j n_{j+1},
	\label{hamiltonian}
\end{equation}
where the creation (annihilation) operators at site $1\leq j\leq L$
are denoted by $c_j^\dagger$ ($c_j$), the nearest-neighbor hopping
amplitude is $J$, the interaction strength is $V$, the onsite
potential (with strength $\lambda$ and exponent $s$) is given by $W_j
= \lambda\, j^s$, and the number operator is $n_j = c_j^\dagger c_j$.

The thermodynamically consistent (Kac) normalization would
be $\lambda\propto L^{-s}$~\cite{Kac1963,Campa2009}, which keeps $W_j$
bounded.  However, following the paradigm of Stark
MBL~\cite{PhysRevLett.122.040606,pnas.1819316116,Morong2021}, given by
$s=1$ and finite $\lambda$, we also keep $\lambda$ fixed for $0<s<1$.
For $s=1$, in the many-body calculations we follow the Stark-MBL
literature~\cite{PhysRevLett.122.040606,pnas.1819316116} and add a
weak curvature term $\alpha j^2/(L-1)^2$ to $W_j$, with $\alpha=1$, to
lift the exact degeneracies of the purely linear potential.  More
generally, any potential $W_j=\lambda L^s f(j/L)$, with smooth
monotonic $f(x)$, should lead to the same scaling with $L$.  The
concrete shape of $f$ only affects prefactors, and our choice of
$f(x)=x^s$ is motivated by the absence of an explicit Hamiltonian
$L$-dependence.  For the Wannier--Stark setup, $s=1$, the field
$dW_j/dj$ is uniform and all single-particle eigenstates are
localized. In the regime $0<s<1$ studied here, the field
$dW_j/dj\propto j^{s-1}$ decreases along the chain, leading to the
fractal phase, based on the semiclassical Bragg reflection mechanism.

\textit{Single-particle fractality.}--- Within the semiclassical
approach~\cite{PhysRevA.94.063643}, the energy dispersion, $E = -2J\cos k + \lambda j^s$, is
written via the quasimomentum $-\pi\leq k\leq \pi$ and the lattice
coordinate $j$. The finite tight-binding bandwidth $4J$ gives rise to
two distinct turning points, the classical one at $k=0$ and the Bragg
one at the band edge $k = \pm\pi$. By invoking the condition of
vanishing group velocity $\partial E/\partial k = 0$, the lattice
coordinates of the two turning points are:
\begin{equation}
j_c = \left(\frac{E+2J}{\lambda}\right)^{1/s}  , \quad j_b = \left(\frac{E-2J}{\lambda}\right)^{1/s}.
\end{equation}
Note that the latter point, where Bragg reflection occurs, exists only
for $E > 2J$.  For $E<2J$, it is replaced by the lower boundary
$j_b=0$ and $j_c$ is replaced by the upper boundary for $j_c>L$.  The
region $j_b < j < j_c$ constitutes the oscillatory propagating window
in which $k$ is real, while $j < j_b$ ($j>j_c$) is Bragg (classically)
forbidden with exponentially decaying amplitudes~\cite{shang2026}.  The width, $\DCB =
j_c - j_b$, determines the spatial extent available for coherent
propagation.  Crucially, it is Bragg reflection here, which leads to
the emergence of fractality without any disorder or random scattering.
The Bohr--Sommerfeld quantization of the phase space bounded by $j_b$
and $j_c$ reproduces the exact single-particle density of
states~\cite{SM}. The scaling of the above wave-function support
$\DCB$ with the system size $L$ determines the single-particle fractal dimension $D$
\begin{equation}
\DCB\sim L^{D(s,\lambda)} \ \leftrightarrow \ D(s,\lambda,L) \equiv \frac{\ln \DCB}{\ln L},
\label{eq:D2_def}
\end{equation}
which at the mid-spectrum energies, $E\sim\lambda(L/2)^s$, yields
\begin{equation}
\DCB\sim (4J/\lambda s)(L/2)^{1-s}\sim L^{1-s}
\  \leftrightarrow \  D=1-s.
\label{eq:analytic_D2}
\end{equation}
Thus, for $s\to0$ the states become ergodic ($D\to1$),
for $s\geq1$~--~localized ($D\to0$), and for $0<s<1$~--~fractal ($0<D<1$).
The representative eigenstates in Fig.~\ref{single_particle_plot}(b) illustrate this picture: for $s=0.5$ (for $s=0.3$ in the inset), the state occupies the broad propagating window.

To test this prediction, we extract the fractal dimension $D_2$ from the system-size scaling of the energy $E_n$-resolved inverse participation ratio,
$I_2=\sum_j|\psi_{n,j}|^4$ of eigenstates with the amplitude $\psi_{n,j}$ at the $j$th site~\cite{SciPostPhys.4.5.025},
\begin{equation}
D_2(E_n)=-\lim_{L\to\infty}\frac{\ln I_2(E_n)}{\ln L}.
\end{equation}
Figure~\ref{single_particle_plot}(c) shows the spectrum-averaged
$\langle D_2\rangle$ in the $s$--$\lambda$ plane.  The contours of
$D(s,\lambda, L)$, Eq.~\eqref{eq:D2_def}, in both the main panel and
the inset closely follow the numerical $D_2$ structure.  For $0<s<1$,
the fractal regime persists for all finite $\lambda$ showing a
deterministic, disorder-free route to single-particle fractality
controlled by the exponent $s$. The inset shows the energy-resolved
$D_2$ at $\lambda=5$, where the entire system remains in the fractal
($0<D_2<1$) regime, showing the absence of a mobility edge.


\begin{figure}[t]
\centering
\includegraphics[width=0.48\textwidth]{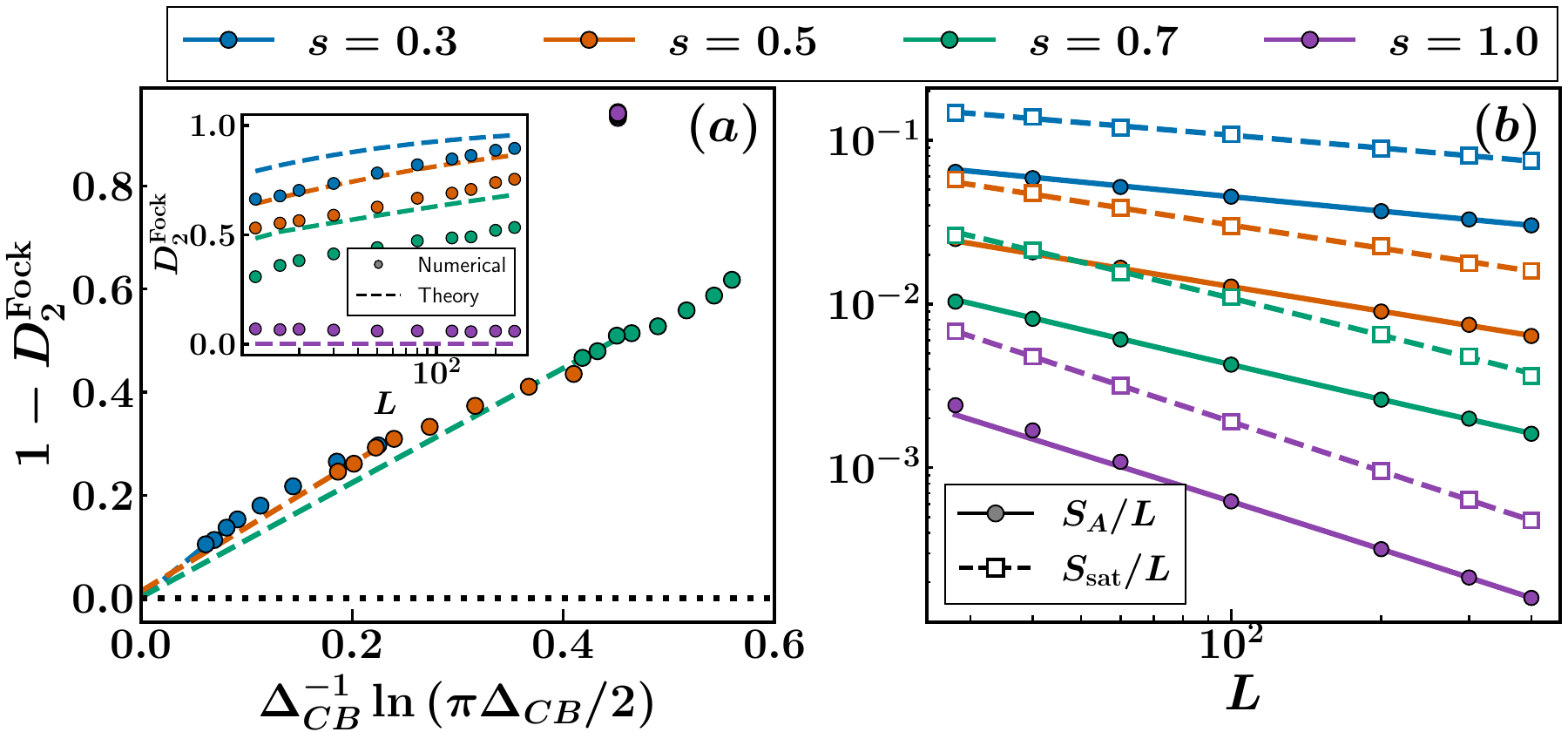}
\caption{Many-body noninteracting limit ($V=0$, $\lambda=5$, $J=1$, $\nu=1/2$).
(a)~$1-D_2^{\rm Fock}(L)$, Eq.~\eqref{eq:D2Fock}, versus $x=\DCB^{-1}\ln(\pi\DCB/2)$.
Dashed lines are linear extrapolations of the large-$\DCB$ data to $x\to0$, dotted line: $D_2^{\rm Fock}=1$.
Inset:
$D_2^{\rm Fock}$ (symbols) and $D^{\rm Fock}(\DCB)$ (dashed lines) versus $L$. 
(b)~Half-chain entanglement entropy density $S_A/L$ of mid-spectrum eigenstates at $\nu=1/4$ (solid symbols) and the saturated value
$S_{\rm sat}/L$ (open symbols) after a quench from the N\'eel state.
Solid (dashed) lines are fits $a+bL^{-p}$ with $a\approx 0$ and $p\approx s$; see Table~\ref{tab:EE_fit} in End Matter.
}
\label{fig:V0}
\end{figure}

\textit{Many-body noninteracting limit.}--- Before switching to an
interacting model, we first focus on the chain filled with $N=\nu L$
fermions at $V=0$.  Throughout this work, we choose $\nu=1/2$, unless
stated otherwise.  Each many-body eigenstate is then a Slater
determinant $|\Psi\rangle=\prod_{n\in\mathcal{N}}
f_n^{\dagger}|0\rangle$ of single-particle orbitals
$f_n^{\dagger}=\sum_j \psi_{n,j}c_j^{\dagger}$, where $\mathcal{N}$ is
the set of $N$ occupied orbitals.  This limit determines what the
single-particle fractality alone implies for the many-body wave
function.  We characterize $|\Psi\rangle$ by the finite-size
Fock-space fractal dimension
\begin{equation}
D_2^{\rm Fock}(L)=-\frac{\ln I_2^{\rm Fock}}{\ln\mathcal{D}},
\qquad
I_2^{\rm Fock}=\sum_{\mathbf{n}}|\langle\mathbf{n}|\Psi\rangle|^{4},
\label{eq:D2Fock}
\end{equation}
where $|\mathbf{n}\rangle$ are occupation-number basis states and $\mathcal{D}=\binom{L}{N}$ is the Hilbert space dimension.
Since $\ln I_2^{\rm Fock}=-D_2^{\rm Fock}\ln\mathcal{D}+\mathcal{O}(1)$, Eq.~\eqref{eq:D2Fock} converges only as $1/\ln\mathcal{D}$.

To estimate ${D}_2^{\rm Fock}$ analytically as $D^{\rm Fock}(\DCB)$, we use the above semiclassical picture and treat each orbital as confined to a block of $\DCB$ sites,
with $\nu\DCB$ mutually orthogonal orbitals per block.
Assuming $|\Psi\rangle$ is spread uniformly over all configurations allowed by this block structure, we obtain\imk{~\cite{SM}}
\begin{equation}
D^{\rm Fock}(\xi)\simeq
\begin{cases}
\dfrac{\nu\ln\xi}{S_\nu}, & \nu\xi<1,\\[10pt]
\dfrac{1}{\xi S_\nu}
\ln \frac{\Gamma(\xi+1)}{\Gamma(\nu\xi+1)\Gamma((1-\nu)\xi+1)}
& \nu\xi\geq 1,
\end{cases}
\label{eq:D2xi}
\end{equation}
where
$\Gamma(x)$ is the gamma function and $S_\nu=-\nu\ln\nu-(1-\nu)\ln(1-\nu)$.
The two branches match at $\nu\DCB=1$, and $D^{\rm Fock}(\DCB)$ vanishes only for $\DCB=1$, when
$|\Psi\rangle$ is a product state. For $\nu\DCB\gg 1$, $D^{\rm Fock}\to 1$ as $\DCB\to\infty$
\begin{equation}
1-D^{\rm Fock}(\DCB)\simeq
\frac{\ln\!\big[2\pi\nu(1-\nu)\DCB\big]}{2\,\DCB\,S_\nu}.
\label{eq:D2asym}
\end{equation}
For $0<s<1$, Eq.~\eqref{eq:D2xi} gives an upper bound for $D_2^{\rm Fock}$,
with the same asymptotic behavior; see the inset to
Fig.~\ref{fig:V0}(a). For $s=1$, $\Delta_{\rm CB}\simeq 4J/\lambda$ is below one lattice site at $\lambda=5$, so the block picture does not apply.

As $\DCB\sim L^{1-s}$ (Eq.~\eqref{eq:analytic_D2}), for $0<s<1$, the
above expression gives just finite-size deviations from ergodicity
$1-D^{\rm Fock}\simeq x\sim \ln L/L^{1-s}\to 0$ for the many-body
states built from fractal single-particle orbitals. Here
$x\equiv\DCB^{-1}\ln(\pi\DCB/2)$ for $\nu=1/2$.  For $s=1$,
$\DCB=\mathcal{O}(L^0)$ and $D^{\rm Fock}<1$, showing typical
Fock-space fractality of MBL states.  $1-D_2^{\rm Fock}(L)$,
Eq.~\eqref{eq:D2Fock}, versus $x$, shown in Fig.~\ref{fig:V0}(a),
linearly extrapolates to zero from large-$\DCB$ data points for all
$s<1$, giving $D^{\rm Fock}\to1$ as $L\to\infty$. The term
$\mathcal{O}(1/\ln\mathcal{D})$ decays faster than $x$ and does not
affect the limit. The data for $s=1$ do not flow towards the origin.

The next ergodicity probe to check is the entanglement entropy $S_A =
-{\rm Tr}\left(\rho_A \ln \rho_A\right)$, capturing the real-space
structure of the states~\cite{RevModPhys.80.517, RevModPhys.82.277}. Here $\rho_A$ is the half-chain reduced
density matrix.  We compute $S_A$ for mid-spectrum eigenstates from
the correlation matrix $C_{ij}=\langle c_i^\dagger c_j\rangle$~\cite{Peschel_2003, PhysRevB.97.125116, Kumar_2026}
restricted to subsystem $A$ as well as the saturated entropy $S_{\mathrm sat}$
after a quench from the N\'eel state (Fig.~\ref{fig:V0}(b)), and fit
it with $S_{A/sat}/L=a+bL^{-p}$ to include the volume ($a = O(1)$) and
sub-volume ($a=0$) law.  The motivation behind this fit is that only
the orbitals whose support set $\DCB$ crosses the bipartition cut
contribute to $S_A$.  As the number of such orbitals is
$\simeq\DCB(L/2)$, and each gives at most $\ln 2$ contribution,
\begin{equation}
S_A\lesssim \ln 2\;\DCB(L/2)\propto L^{1-s},
\label{eq:SAbound}
\end{equation}
leading to a sub-volume law for all $0<s< 1$ and an area law for
$s=1$.  The above fit gives $a\approx 0$ and $p\approx s$ for all
	$s$ and both $S_{A/sat}$, which excludes the volume law [Fig.~\ref{fig:V0}(b) and Table~\ref{tab:EE_fit} in End Matter], in agreement with Eq.~\eqref{eq:SAbound}.
Thus, the noninteracting limit separates two notions of ergodicity:
for $0<s<1$, many-body states are asymptotically ergodic in Fock space
($D_2^{\rm Fock}\to 1$), yet their entanglement obeys a sub-volume law
$S\propto L^{1-s}$ inherited from the single-particle windows.

\begin{figure}[t]
\centering
\includegraphics[width=\columnwidth]{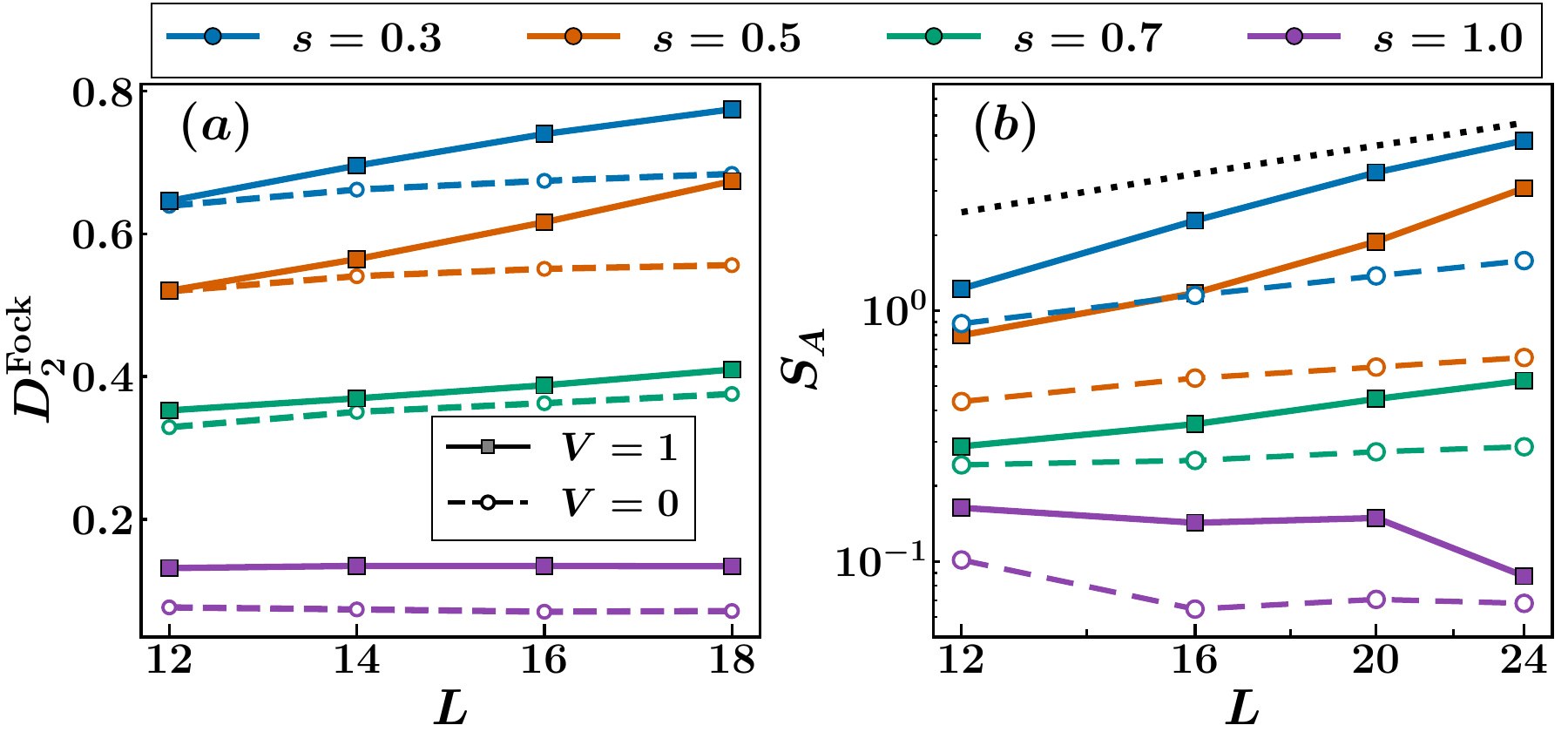}
\caption{Interacting ($V=1$, solid) versus noninteracting ($V=0$,
dashed) mid-spectrum eigenstates at $\lambda=5$.
(a) Fock-space fractal dimension $D_2^{\rm Fock}$ versus $L$ for $\nu=1/2$.
(b) Half-chain entanglement entropy $S_A$ versus $L$ for $\nu=1/4$; the dotted line is the Page value~\cite{PhysRevLett.71.1291, PhysRevLett.119.220603}.
}
\label{fig:V1}
\end{figure}


\textit{Many-body interacting case.}--- Any volume-law entanglement at
$V\neq 0$ must therefore be generated by interactions.  Let us consider
this interacting case, Eq.~\eqref{hamiltonian} with $V=1$, and compare
it with the noninteracting results.  Usually the interaction spreads
eigenstates further in Fock space and this agrees well with the
results for mid-spectrum-state fractal dimensions, $D_2^{\rm Fock}$,
for $V=0$ and $V=1$ for all $s<1$ (Fig.~\ref{fig:V1}(a)), as $D_2^{\rm
  Fock}(V=1)$ is above $D_2^{\rm Fock}(V=0)$ and grows faster with
$L$.  With $D_2^{\rm Fock}(V=0)\to1$ in Fig.~\ref{fig:V0}(a), this
proves ergodicity for the interacting eigenstates.  For $s=1$,
$D_2^{\rm Fock}$ stays small and independent of $L$ for both values of
$V$, consistent with Stark many-body
localization~\cite{PhysRevLett.122.040606}.

The contribution from the interaction is qualitatively crucial for the
mid-spectrum-eigenstate entanglement entropy $S_A$ as illustrated in
Fig.~\ref{fig:V1}(b), where the sub-volume law of $S_A(V=0)$ turns to
volume law due to the interaction (at least at $s\leq 0.5$),
$S_A(V=1)$ grows linearly with $L$, with a slope close to that of the Page value at $\nu=1/4$.  For
$s=0.7$, the accessible sizes are not enough to capture this volume
law, but we expect that it will happen in the thermodynamic limit for
all $s<1$ due to the dephasing mechanism of local
interactions~\cite{DeTomasi_2019_MBL_dephasing}. For $s=1$, $S_A$
remains area-law.

\begin{figure}
    \centering
    \includegraphics[width=0.48\textwidth]{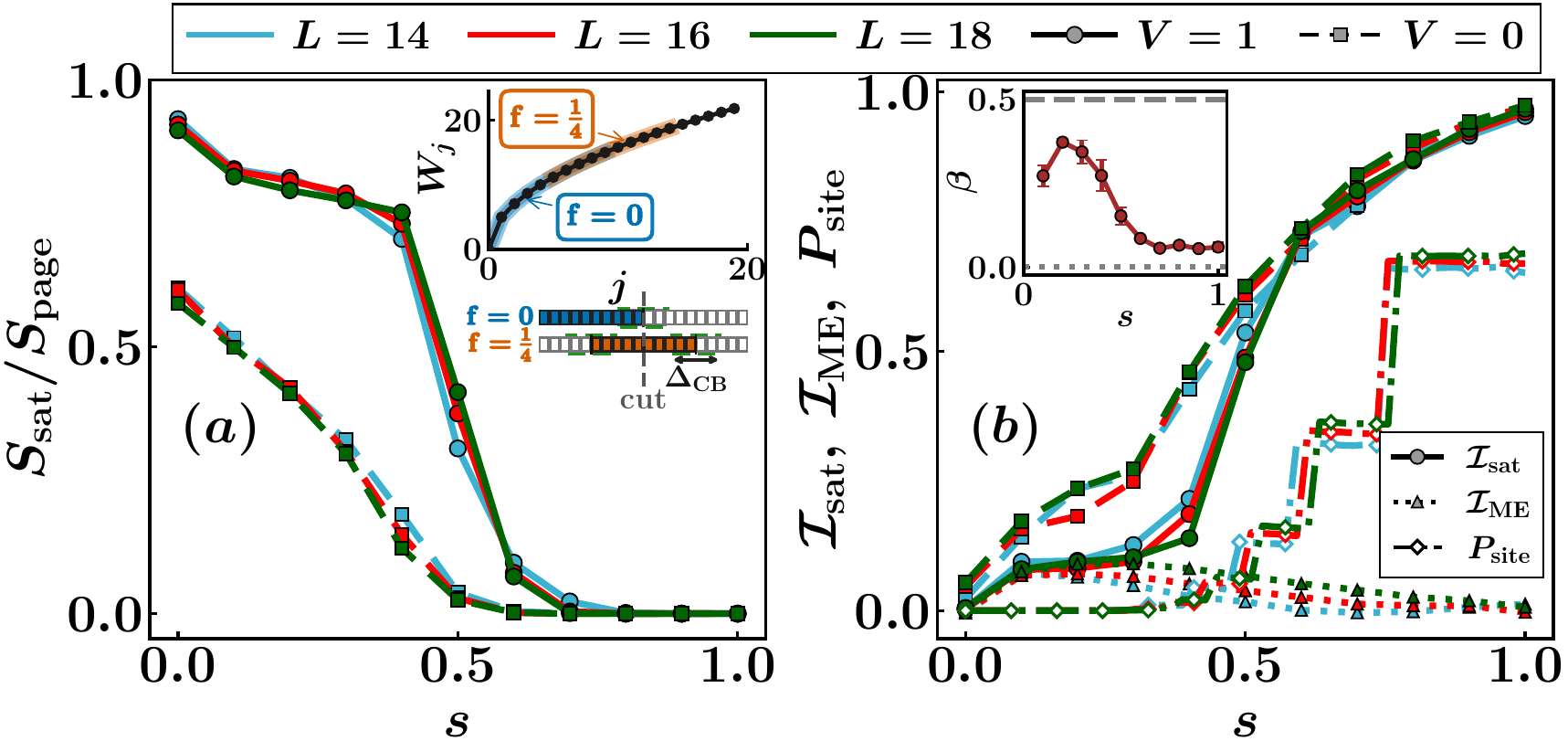}
\caption{(a),(b)~Post-quench saturated values from the $f=0.25$ state for $L=14,16,18$, $\lambda=5$ of
		(a)~half-chain entanglement $S_{\rm sat}/S_{\rm Page}$ and (b)~imbalance $\mathcal{I}_{\rm sat}$ for $V=1$ (solid) and $0$ (dashed).
		Inset of (a), top: energy determination of the initial domain-wall states $f=0$ and $0.25$ for $L=20$, $s=0.5$.
		Bottom: real-space picture of those states, with shaded regions of width $\sim\DCB\propto L^{1-s}$ around each wall where particles can move.
		In (b), the dotted (dash-dotted) line stands for microcanonical values $\mathcal{I}_{\rm ME}$ at $V=1$ (fraction of sites $P_{\rm site}$ in domains longer than $\DCB=L^{1-s}$), averaged over mid-spectrum product states.
		Inset of (b) checks ETH ($\beta=1/2$) with the exponent $\beta$ of the imbalance fluctuations.}
\label{fig:dyn}
\end{figure}

As both static probes, $D_2^{\rm Fock}$ and $S_A$, show eigenstate
ergodicity, we switch to more subtle dynamical aspects of the
(presumably NEE) phase.  To probe dynamics, we quench from a
domain-wall (DW) state in which the $N=L/2$ particles fill the block
$fL<j\le(f+1/2)L$ and choose $f\simeq 0.25$ to ensure the energy
$E_{\rm DW}\simeq VL/2+\lambda
L^{1+s}[(f+\tfrac12)^{1+s}-f^{1+s}]/(1+s)$ of the initial state
$|\psi_0\rangle$ in the spectral bulk (see Fig.~\ref{fig:dyn}(a)
and~\cite{SM}).  We focus on the saturation values $S_{\rm sat}$ and
$\mathcal{I}_{\mathrm{sat}}$ of the entanglement entropy and the
imbalance $\mathcal{I}=(N_{\rm in}-N_{\rm out})/N$ after the quench.
Here $N_{\rm in}$ ($N_{\rm out}$) is the number of particles inside
(outside) the initially filled block.

The interactions lift subvolumic growth of $S_{\rm sat}(V=0)$ (
Eq.~\eqref{eq:SAbound}), dephase the occupied orbitals with respect to each other and build up a volumic entanglement (Fig.~\ref{fig:dyn}(a)) for
$s\lesssim 0.5$, without requiring particle transport through the
sample~\cite{DeTomasi_2019_MBL_dephasing}.  Around $s\simeq0.5$,
$S_{\rm sat}(V=1)/S_{\rm Page}$ drops sharply, and the $V=0$ and $V=1$
curves merge.

Saturation values $\mathcal{I}_{\rm sat}(V=1)$ of the imbalance,
averaged over $t\in[10^4,10^5]$ show similar behavior
(Fig.~\ref{fig:dyn}(b)).  The equilibration is confirmed by its small
deviations from the infinite-time diagonal ensemble value,
$\mathcal{I}_{\rm DE}=\sum_n|c_n|^2\langle n|\mathcal{I}|n\rangle$
with $c_n=\langle n|\psi_0\rangle$\imk{~\cite{SM}.}  The
noninteracting limit $\mathcal{I}_{\rm sat}(V=0)$ puts an upper
bound, while the microcanonical value $\mathcal{I}_{\rm ME}$, i.e.,
$\langle n|\mathcal{I}|n\rangle$, averaged over eigenstates in a
narrow window around $E_{\rm DW}$ puts a lower bound.
$\mathcal{I}_{\rm ME}$ stays close to $0$ for all values of $s$, while
$\mathcal{I}_{\rm sat}(V=0)$ can relax only at the scale of $\DCB \sim
L^{1-s}$ as the occupation of each orbital is conserved within the
block profile.  $\mathcal{I}_{\rm sat}(V=1)$ grows from nearly zero at
small $s$ to almost one at $s=1$, correspondingly merging with the
bounds $\mathcal{I}_{\rm ME}$ and $\mathcal{I}_{\rm sat}(V=0)$ in
these limits.  This shows that the system retains its memory at least
for $s\gtrsim 0.5$.

To understand the above results and the crossover at $s\simeq 0.5$, we
focus on two aspects: accessibility of the energy shell and the
spatial spread.  These are based on the hierarchy of energy scales in
Eq.~\eqref{hamiltonian}.  The largest energy scale $E_{\rm pot} \sim
\lambda L^{1+s}$ is given by the sublinear potential $W_j = \lambda
j^s$ and gives the correspondence between center-of-mass and
energy density.  The smallest one is given by the kinetic term,
$E_{\rm kin} \sim J \DCB \sim L^{1-s}$ as the orbital dynamics is
confined within the propagating windows.  The interaction sets the
intermediate scale $E_{\rm int} \sim V L$.

The initial domain-wall state should be able to reach an extensive
number of random product states to thermalize, but these states have
energy fluctuations both in the interaction and the potential terms.
As the domain wall maximizes the interaction term $E_{\rm int}^{\rm
  DW} = V L/2$, its fluctuations with respect to the random states
(with many smaller domains) are of the same order $\delta E_{\rm
  int}\sim |E_{\rm int}^{\rm DW}-E_{\rm int}|\sim V L$.  At the same
time, in the spectral bulk (at $f\simeq 0.25$ for the domain wall),
the random-state potential term spread is given by the central limit
theorem fluctuations $\delta E_{\rm pot} \sim E_{\rm pot}/\sqrt{L}
\sim \lambda L^{1/2+s}$.  Combining these two, one can see that for
$s>1/2$, the interaction cannot overcome the differences in the state
potential energies and put the initial domain-wall state in resonance
with the typical random product states.

In the opposite case of $s<1/2$, where from the purely energetic
perspective the domain-wall state should thermalize, the situation is
more subtle.  The interactions scatter particles between orbitals with
overlapping propagation windows; thus, only particles within the
distance $\sim\DCB$ from a wall can leave or enter the block, and
interactions do not extend this range.  This picture can be made more
concrete and the lower bound for $\mathcal{I}_{\rm sat}(V=1)$,
stricter than $\mathcal{I}_{\rm ME}$, can be found.  Indeed, a product
state in the occupation basis consists of domains of filled or empty
sites with lengths $\ell_a$.  As any domain longer than the spreading
length $\DCB\sim L^{1-s}$ cannot melt completely, we compute the
fraction of sites in such big domains, $P_{\rm site}=\langle
L^{-1}\sum_a\ell_a\,\theta(\ell_a-\DCB)\rangle$, averaged over the
mid-spectrum product states in an interval, given by the above energy
fluctuations $\min(VL,\lambda L^{s+1/2})$.  The results for $P_{\rm
  site}$ (Fig.~\ref{fig:dyn}(b)), vanishing for $s\lesssim0.3$ and
finite above, put a stricter lower bound on the imbalance from the
real-space perspective, confirming its finiteness at least for
$s>1/2$, and hence the initial-state memory despite Fock-space
ergodicity and the expected volume-law entanglement of eigenstates.

\begin{figure}[H]
	\centering
	\includegraphics[width=\textwidth]{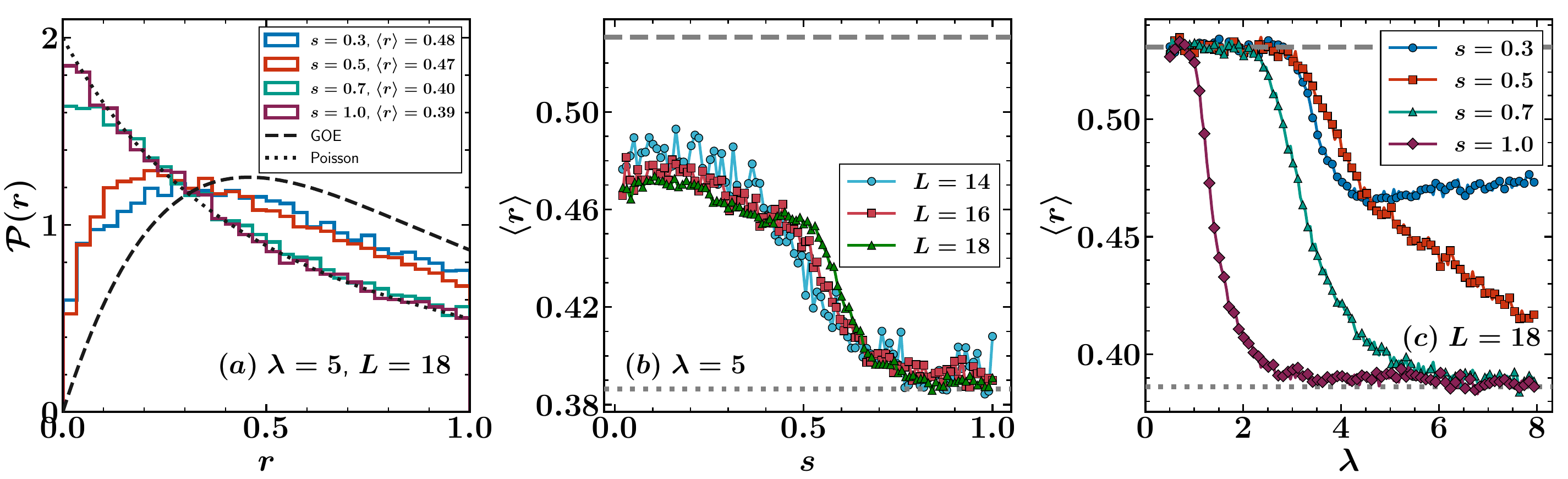}   
	
	\caption{Level statistics of the interacting model ($V=1$, $J=1$, $\nu=1/2$).
		(a)~Distribution $\mathcal{P}(r)$ of the gap ratio at $\lambda=5$, $L=18$, compared with the GOE (dashed) and Poisson (dotted) distributions.
		(b)~Mean gap ratio $\langle r\rangle$ versus $s$ at $\lambda=5$ for different system sizes.
		(c)~$\langle r\rangle$ versus $\lambda$ for different $s$ values.
		In (b) and (c), the gray dashed and dotted lines mark the GOE ($\approx0.53$) and Poisson ($\approx0.39$) values, respectively.}
	
	\label{level_stat}
\end{figure}

To be on the safe side, we also test the eigenstate thermalization
hypothesis directly through the spread $\sigma$ of $\langle
n|\mathcal{I}|n\rangle$ over the mid-spectrum eigenstates.  Fitting
$\sigma\propto\mathcal{D}^{-\beta}$, with the Hilbert space dimension
$\mathcal{D}$, over $L=14$--$18$, we find $\beta\gtrsim 0.2-0.3$ for
$s\lesssim0.4$, approaching the ETH prediction
$\sigma\propto\mathcal{D}^{-1/2}$~\cite{PhysRevE.87.042135, PhysRevE.89.042112} and
$\beta\simeq0$ otherwise (see the inset of Fig.~\ref{fig:dyn}(b)).
Another observable sensitive to this NEE phase is the energy
level-spacing ratio, which lies between the Poisson and Wigner-Dyson
values (Fig.~\ref{level_stat} in End Matter).

\textit{Conclusion.}--- We have shown that a sublinear onsite
potential $W_j=\lambda j^s$ with $0<s<1$ provides a disorder-free
route to nonergodic extended phases in a three-fold manner.  For a
single particle, the competition between classical and Bragg turning
points defines a propagating window $\DCB\propto L^{D}$, scaling in a
fractal manner $D\simeq1-s$ with $L$.  Without interactions, Slater
determinants of these orbitals become ergodic in Fock space, $D_2^{\rm
  Fock}\to1$, but their entanglement obeys a sub-volume law $S_A\sim
L^{D}$, bounded by $\DCB$.  Interactions, in turn, push eigenstates to
exhibit volume-law entanglement, while preserving Fock-space
ergodicity.  However, near $s\simeq1/2$ the quench dynamics shows a
crossover from thermalizing behavior at small $s$ to the non-thermal
values at larger $s$ as shown both in terms of entanglement $S_{\rm
  sat}$ and imbalance $\mathcal{I}_{\rm sat}$.  Extended eigenstates
combined with this violation of ETH identify a nonergodic extended
phase for $s\gtrsim1/2$.

Since, at accessible sizes, we cannot exclude very slow relaxation of
the type reported for tilted chains~\cite{PhysRevB.109.115120}, we
supplement our numerics with analytical arguments, both energetic and
real-space, for why $s\simeq 1/2$ shows critical behavior.  To sum up,
our results show that neither Fock-space ergodicity nor volume-law
entanglement alone establishes ergodicity, allowing the possibility of
NEE as a distinct phase of matter.  Our model realizes this with a
single smooth power-law potential, without disorder, quasiperiodicity,
or spin-orbit coupling.  Since $s$ controls $\DCB$ continuously, the
mechanism is directly accessible in cold-atom experiments with
programmable optical potentials, where domain-wall imbalance is
routinely measured.  More broadly, engineering the gradient of a
smooth potential offers a simple route to fractality and nonergodic
extended behavior without disorder.

\textit{Acknowledgments---} We are grateful to
the High Performance Computing (HPC) facility at IISER Bhopal, where
most of the calculations in this project were run. M.K. is grateful to the
Council of Scientific and Industrial Research (CSIR), India, for his
PhD fellowship.
I.M.K. acknowledges support by the French National Research Agency (ANR) under the France 2030 program, reference `ANR-25-CFFS-0019' and the TIRIS (Toulouse Initiative for Research's Impact on Society) Blockbuster Programme, co-financed by ANR under the France 2030 programme, the Occitanie Region, and the European Regional Development Fund (ERDF). We acknowledge the National Supercomputing Mission (NSM), supported by MeitY and DST, Government of India, and C-DAC, Pune, for providing computational resources on the 20 PF PARAM Rudra supercomputer.

\bibliography{refs}

\onecolumngrid
\begin{center}
	{\large\bfseries End Matter}
\end{center}
\vspace{4pt}

\twocolumngrid

\section{Many-body noninteracting case: Scaling of the entanglement entropy}
\label{sec:EE_fit}

Here we give the details of the fits in Fig.~2(b). For $V=0$, Eq.~(9) predicts $S/L \sim L^{-s}$, where $S$ is the eigenstate entropy $S_A$ or the saturated entropy $S_{\rm sat}$. We fit the data with
\begin{equation}
	\frac{S}{L} = a + b\,L^{-p}, \label{eq:EE_fit}
\end{equation}
where $a>0$ means a volume law, $a=0$ with $0<p<1$ means a sub-volume law, and $a=0$ with $p=1$ means an area law. The results are given in Table~\ref{tab:EE_fit}. All fits have $R^2>0.99$. In the fits, we leave out the smallest system sizes to reduce finite-size effects.

The offset $a\approx 0$ for all values of $s$, and $S/L$ keeps decreasing with $L$ up to the largest size. This rules out a volume law within the accessible system sizes. The exponent $p$ is within about $5\%$ of $s$ in all cases, except for $S_{\rm sat}$ at $s=0.3$, where $p=0.23$. The data are thus consistent with the sub-volume law $S\sim L^{1-s}$ for $0<s<1$ and the area law for $s=1$.

\begin{table}[t]
	\caption{Fit results for $S_A$ and $S_{\rm sat}$ at $V=0$, $\lambda=5$, obtained from Eq.~\eqref{eq:EE_fit}. The last column is the value of $S/L$ at $L=400$, in units of $10^{-2}$.}
	\label{tab:EE_fit}
	\begin{ruledtabular}
		\begin{tabular}{ccccc}
			& $s$ & $p$ & $a$ & $S/L$ $(\times 10^{-2})$ \\
			\hline
			$S_A$         & $0.3$ & $0.31$ & $0.00$  & $3.02$ \\
			& $0.5$ & $0.51$ & $0.00$  & $0.64$ \\
			& $0.7$ & $0.73$ & $0.00$  & $0.16$ \\
			& $1.0$ & $0.95$ & $0.00$  & $0.02$ \\
			\hline
			$S_{\rm sat}$ & $0.3$ & $0.23$ & $-0.01$ & $7.48$ \\
			& $0.5$ & $0.48$ & $0.00$  & $1.59$ \\
			& $0.7$ & $0.71$ & $0.00$  & $0.36$ \\
			& $1.0$ & $1.00$ & $0.00$  & $0.05$ \\
		\end{tabular}
	\end{ruledtabular}
\end{table}

\section{Many-body Interacting case: Level statistics}

A basis-independent way to test for ergodicity is the statistics of the energy levels.
We use the gap ratio~\cite{PhysRevB.75.155111, PhysRevB.91.081103}
\begin{equation}
	r_n=\frac{\min(\delta_n,\delta_{n+1})}{\max(\delta_n,\delta_{n+1})},
	\qquad \delta_n=E_{n+1}-E_n,
	\label{eq:SM_r}
\end{equation}
where $E_n$ are the ordered many-body eigenenergies in the sector with fixed particle number $N$.
Since $r_n$ is a ratio of neighboring spacings, it does not depend on the local density of states, and no spectral unfolding is needed.

For uncorrelated (Poisson) levels, typical of localized systems, the distribution of $r\in[0,1]$ is~\cite{PhysRevLett.110.084101}
\begin{equation}
	\mathcal{P}_{\rm P}(r)=\frac{2}{(1+r)^2},
	\label{eq:SM_Poisson}
\end{equation}
with $\langle r\rangle_{\rm P}\approx0.39$.
Our Hamiltonian is real, so an ergodic system follows the Gaussian orthogonal ensemble (GOE), for which~\cite{PhysRevLett.110.084101}
\begin{equation}
	\mathcal{P}_{\rm GOE}(r)=\frac{27}{4}\,\frac{r+r^2}{(1+r+r^2)^{5/2}},
	\label{eq:SM_GOE}
\end{equation}
with $\langle r\rangle_{\rm GOE}\approx0.53$.
Values of $\langle r\rangle$ between these two limits show that the levels are neither uncorrelated nor fully repelled.

Figure~\ref{level_stat} shows the level statistics of the interacting model.
At $\lambda=5$, the distribution $\mathcal{P}(r)$ for $s=1$ follows the Poisson curve, Fig.~\ref{level_stat}(a), as expected for Stark MBL, and $s=0.7$ is already close to it.
For $s=0.3$ and $0.5$, $\mathcal{P}(r)$ lies between the two limits: small gaps are suppressed, but $\mathcal{P}(0)$ stays finite, so level repulsion is only partial.
The mean value $\langle r\rangle$ in Fig.~\ref{level_stat}(b) shows the same picture as a function of $s$.
For $s\lesssim0.4$, it stays at $\langle r\rangle\approx0.47$--$0.49$, well below the GOE value, then drops around $s\simeq0.5$--$0.6$, and reaches the Poisson value for $s\gtrsim0.7$.
At small $s$, $\langle r\rangle$ does not approach the GOE value with increasing $L$ at accessible sizes.
Figure~\ref{level_stat}(c) shows how this depends on $\lambda$.
For small $\lambda$, all curves start at the GOE value.
With increasing $\lambda$, $\langle r\rangle$ drops to the Poisson value, and this happens at larger $\lambda$ for smaller $s$.

These results agree with the quench dynamics. The drop of $\langle r\rangle$ occurs at the same $s\simeq 0.5$ as the crossover in $S_{\rm sat}$ and $\mathcal{I}_{\rm sat}$. For $s\gtrsim 0.5$, the Poisson-like statistics is consistent with the memory of the initial state seen in the imbalance. Since Poisson statistics alone cannot distinguish an NEE phase from a localized one, the extended nature of these states follows from $D_2^{\rm Fock}$ and $S_A$ (Fig.~\ref{fig:V1}). For smaller $s$, $\langle r\rangle$ stays below the GOE value at accessible sizes, in line with the exponent $\beta<1/2$ of the imbalance fluctuations.

\end{document}


\title{Supplemental Material: Ergodic in Fock Space, Frozen in Real Space: NEE phase in a Disorder-Free Model}

\author{Manish Kumar}
\affiliation{Department of Physics, Indian Institute of Science Education and Research, Bhopal, Madhya Pradesh 462066, India}
\author{Vatsana Tiwari}
\affiliation{Department of Physics, Indian Institute of Technology Bombay, Mumbai 400076, India}
\author{Ivan M. Khaymovich}
\affiliation{Univ. Toulouse, CNRS, Laboratoire de Physique Th{\'e}orique, Toulouse, France}
\author{Auditya Sharma}
\affiliation{Department of Physics, Indian Institute of Science Education and Research, Bhopal, Madhya Pradesh 462066, India}
\date{\today}

\maketitle

\section{Single-Particle case}

\subsection{Semiclassical density of states}

\begin{figure}
\includegraphics[width=\linewidth]{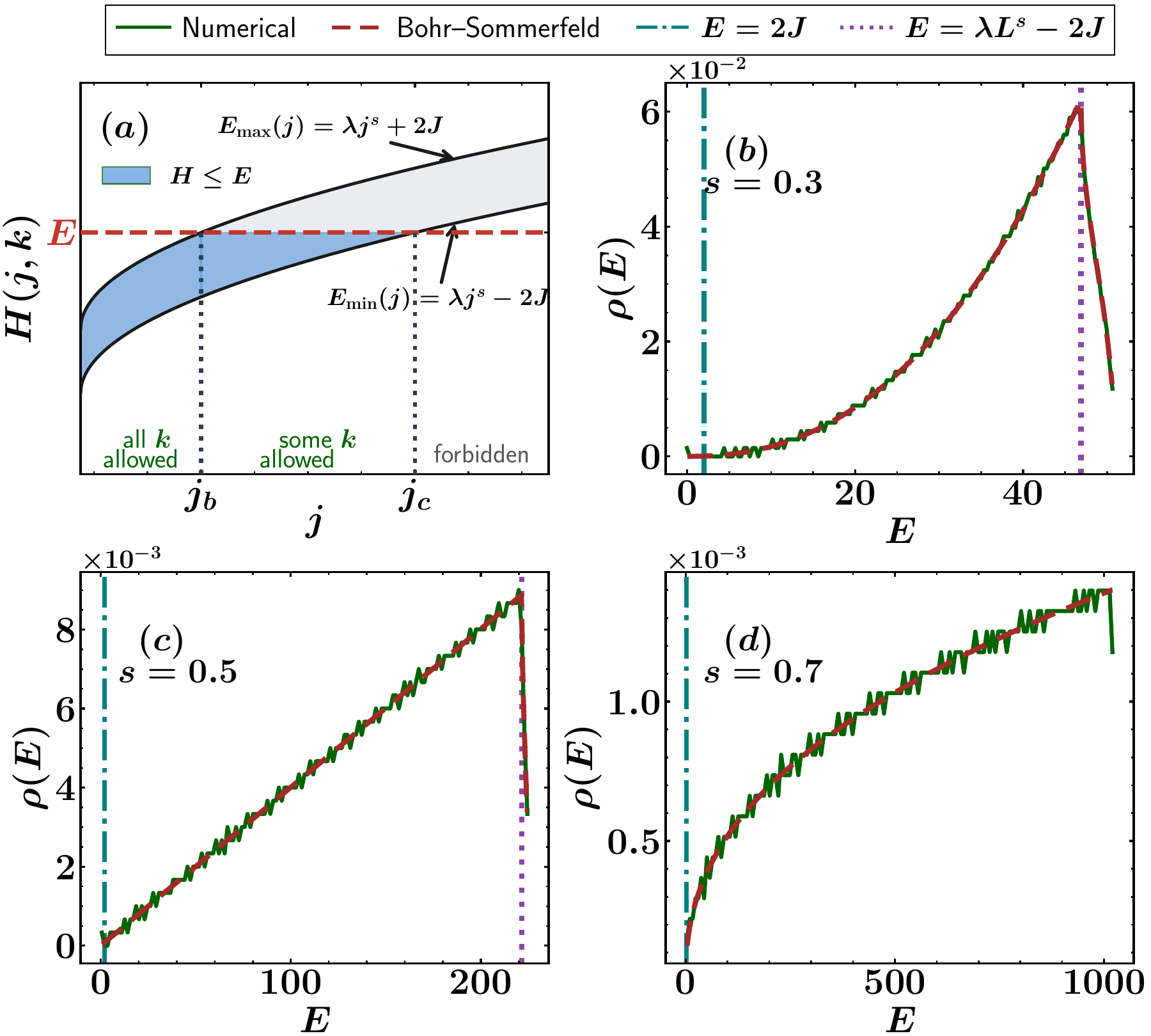}
\caption{(a) Local energy band $\lambda j^s\pm2J$ and the three
regions at energy $E$: all $k$ allowed ($j<j_b$), some $k$ allowed
($j_b\le j\le j_c$), and forbidden ($j>j_c$). (b)--(d) Density of
states from exact diagonalization (green) and from
Eq.~\eqref{eq:rho} (brown) for $s=0.3$, $0.5$ and $0.7$, with
$\lambda=5$ and $L=2000$. The dash-dotted line marks $E=2J$ and the dotted line marks $E=\lambda L^s-2J$. Both densities of states are normalized to unit area.}
\label{fig:dos}
\end{figure}

We consider a single particle on an open chain of $L$ sites,
\begin{equation}
H=-J\sum_{j=1}^{L-1}\left(c_j^\dagger c_{j+1}+{\rm h.c.}\right)
+\lambda\sum_{j=1}^{L} j^s n_j .
\label{eq:H1p}
\end{equation}
For large $L$ we treat the site index $j$ and the quasimomentum $k$ as
conjugate variables. The semiclassical Hamiltonian is
\begin{equation}
H(j,k)=-2J\cos k+\lambda j^s ,
\label{eq:Hcl}
\end{equation}
with $k\in[-\pi,\pi]$ at every $j$. At fixed $j$, the energy lies in a
local band between $E_{\min}(j)=\lambda j^s-2J$ ($k=0$) and
$E_{\max}(j)=\lambda j^s+2J$ ($k=\pm\pi$).
For a given energy $E$, the chain splits into three regions
[Fig.~\ref{fig:dos}(a)]. Close to the origin, $E>E_{\max}(j)$ and all
$k$ are allowed. Further out, $E$ cuts through the local band. Here
only $|k|\le k_0(j)$ is allowed, with
\begin{equation}
k_0(j)=\arccos\!\left(\frac{\lambda j^s-E}{2J}\right).
\label{eq:k0}
\end{equation}
Far from the origin, $E<E_{\min}(j)$ and the particle cannot reach
these sites. The regions are separated by the Bragg turning point
$j_b$, where $k_0=\pi$, and the classical turning point $j_c$, where
$k_0=0$:
\begin{align}
 j_b(E)=&\max\!\left[0,\min\!\left(L,\Big(\tfrac{E-2J}{\lambda}\Big)^{1/s}\right)\right], \nonumber \\
j_c(E)=&\min\!\left[L,\Big(\tfrac{E+2J}{\lambda}\Big)^{1/s}\right].
\label{eq:turning}
\end{align}

Following Bohr--Sommerfeld, the number of states with energy below $E$
is the phase-space area with $H(j,k)\le E$, divided by $2\pi$,
\begin{equation}
n(E)=\frac{1}{2\pi}\int_0^L dj\int_{-\pi}^{\pi}dk\,
\Theta\big(E-H(j,k)\big).
\label{eq:nE_def}
\end{equation}
The three regions contribute $2\pi$, $2k_0(j)$ and $0$ to the $k$
integral. This gives
\begin{equation}
n(E)=j_b(E)+\frac{1}{\pi}\int_{j_b}^{j_c}
\arccos\!\left(\frac{\lambda j^s-E}{2J}\right)dj .
\label{eq:nE}
\end{equation}
The first term counts the sites where all $k$ are allowed. Without it,
$n(E)$ would miss the states near the origin.

The density of states is $\rho(E)=dn/dE$. We differentiate the
integral with the Leibniz rule. The integrand equals $0$ at $j_c$ and
$\pi$ at $j_b$, so the boundary term is $-\,dj_b/dE$. It cancels the
derivative of the first term in Eq.~\eqref{eq:nE}, and we obtain
\begin{equation}
\rho(E)=\frac{1}{\pi}\int_{j_b(E)}^{j_c(E)}
\frac{dj}{\sqrt{4J^2-(\lambda j^s-E)^2}} .
\label{eq:rho}
\end{equation}
This expression is always positive. The limits in
Eq.~\eqref{eq:turning} give three energy regimes. For
$-2J<E<2J$, $j_b=0$ and only the classical turning point is inside
the chain. For $2J<E<\lambda L^s-2J$, both turning points are inside.
For $\lambda L^s-2J<E<\lambda L^s+2J$, $j_c=L$ and only the Bragg
turning point remains. The inverse square-root singularities at the
turning points are integrable. In practice we evaluate
Eq.~\eqref{eq:nE} on an energy grid and take the derivative
numerically. Figure~\ref{fig:dos}(b)--(d) compares Eq.~\eqref{eq:rho} with the
density of states from exact diagonalization of
Eq.~\eqref{eq:H1p}. The two agree for all $s$ shown.

\begin{figure}
    \centering
    \includegraphics[width=\linewidth]{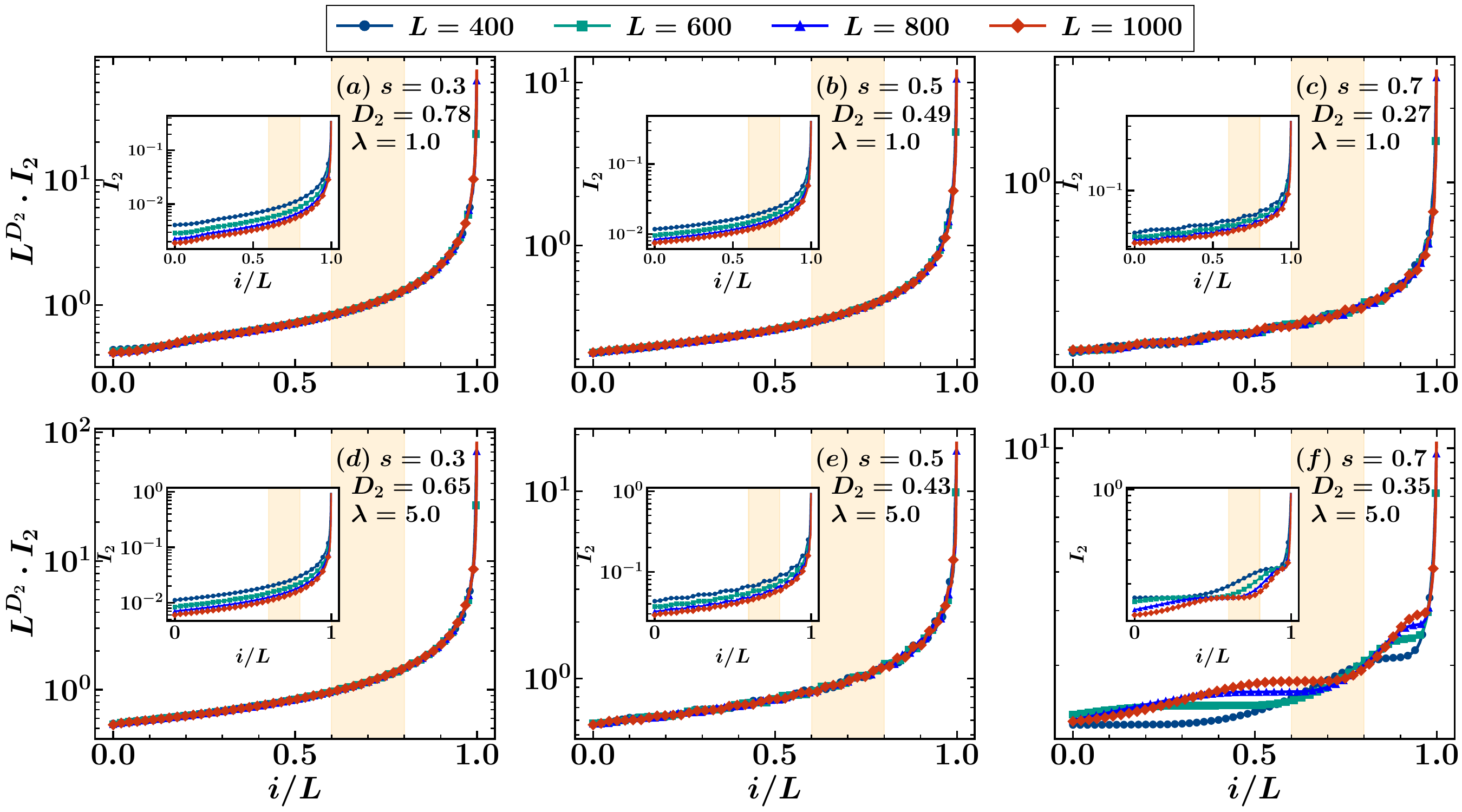}   

    \caption{IPR collapse plots for different system sizes. The horizontal axis represents the normalized index $i/L$ of the eigenstates, sorted in ascending order of $I_2$, while the vertical axis shows the rescaled quantity $L^{D_2} I_2$. Panels (a)–(c) correspond to $s=0.3$, $0.5$, and $0.7$, respectively, for onsite potential strength $\lambda=1$. Panels (d)–(f) show the corresponding results for $\lambda=5$ at the same values of $s$. The main panels display the collapse of fractal states using $D_2$ extracted from the scaling of $\ln \langle I_2 \rangle$ with $\ln L$, while the insets show the unscaled $I_2$. The light yellow region indicates the range of states over which the averaging is performed to determine $D_2$. All results are shown for system sizes up to $L=1000$ with hopping amplitude $J=1$.}
        
    \label{IPR_collapse}
\end{figure}

\subsection{IPR collapse analysis}
To further confirm the nature of the eigenstates, we analyze the scaling of the inverse participation ratio with system size. For a system of size $L$, the IPR is expected to follow a power-law scaling $I_2 \sim L^{-D_2}$, where $D_2$ is the corresponding fractal dimension. This scaling form provides a convenient way to distinguish different types of states through data collapse: by rescaling the IPR as $L^{D_2} I_2$, curves obtained for different system sizes collapse onto a single curve when the appropriate value of $D_2$ is used. We extract $D_2$ from the system-size dependence of the averaged IPR,
\begin{equation}
	\ln\langle I_2\rangle = -D_2\ln L + {\rm const},
	\label{eq:SM_D2fit}
\end{equation}
by a linear fit of $\ln\langle I_2\rangle$ versus $\ln L$ over $L=400$--$1000$.
For each $L$, we sort the eigenstates in ascending order of $I_2$ and label them by $i=1,\dots,L$. Here $\langle\cdot\rangle$ denotes the average over eigenstates in the window $0.6\le i/L\le 0.8$, shaded in Fig.~\ref{IPR_collapse}.

The results of the collapse analysis for different values of $s$ are shown in Fig.~\ref{IPR_collapse}.
The insets show the unscaled $I_2$, which decreases with $L$ for all $s$, so the states are not localized.
For $\lambda=1$ [Figs.~\ref{IPR_collapse}(a)--(c)], the rescaled curves for different system sizes collapse for all states with a single value $D_2\approx0.78$, $0.49$, and $0.27$ for $s=0.3$, $0.5$, and $0.7$, respectively.
These values are close to the analytical estimate $D=1-s$, and $0<D_2<1$ for all states, confirming the fractal nature of the eigenstates without a mobility edge.

For $\lambda=5$ [Figs.~\ref{IPR_collapse}(d)--(f)], the collapse gives $D_2\approx0.65$, $0.43$, and $0.35$ for $s=0.3$, $0.5$, and $0.7$, respectively.
The difference from the $\lambda=1$ values is a finite-size effect.
The propagating window $\DCB\simeq(4J/\lambda s)(L/2)^{1-s}$ carries a $\lambda$-dependent prefactor, which shifts the finite-size estimate $\ln\DCB/\ln L$ by a correction of order $1/\ln L$, while the asymptotic value $D=1-s$ does not depend on $\lambda$.
For $s=0.7$ at $\lambda=5$, the propagating window is only $\DCB\approx7$ sites even for $L=1000$, so $I_2$ changes in discrete steps as the window grows, and the collapse with a single $D_2$ is not yet reached at accessible sizes [Fig.~\ref{IPR_collapse}(f)].
At $\lambda=1$, where the window is larger, the collapse for $s=0.7$ is good [Fig.~\ref{IPR_collapse}(c)].

\begin{figure}
	\includegraphics[width=\columnwidth]{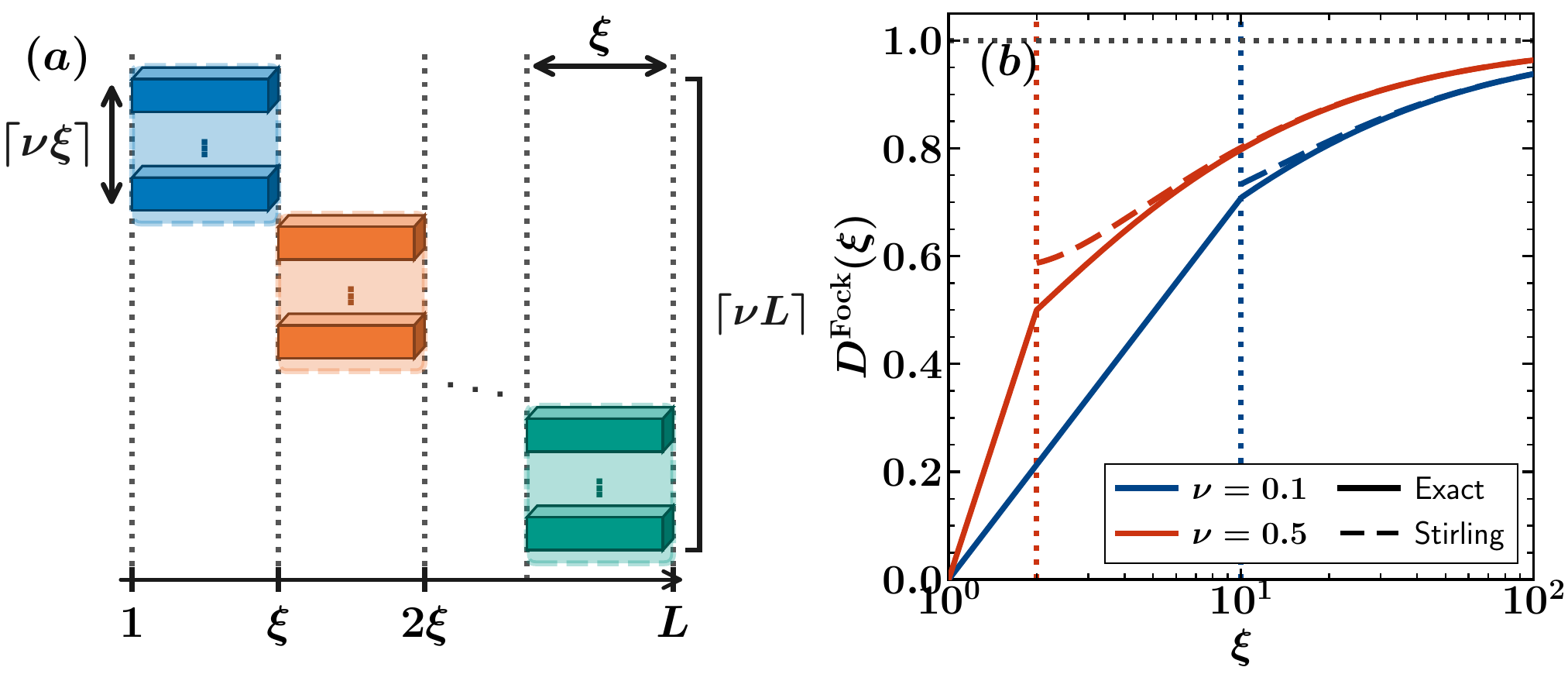}
	\caption{(a)~Block picture used to estimate $D^{\rm Fock}$: the chain of $L$ sites is divided into $L/\xi$ non-overlapping blocks of length $\xi$, each occupied block hosting $\lceil\nu\xi\rceil$ mutually orthogonal orbitals.
		(b)~$D^{\rm Fock}(\xi)$ for $\nu=0.1$ and $0.5$. Solid lines: exact form, Eq.~\eqref{eq:D2xi}; dashed lines: Stirling form, which jumps at $\nu\xi=1$ (vertical dotted lines). The horizontal dotted line marks $D^{\rm Fock}=1$.}
	\label{fig:SM_DFock}
\end{figure}

\section{Many-body noninteracting case: Fock-space fractal dimension}

To estimate $D_2^{\rm Fock}$ analytically, we use the semiclassical
picture above, in which each orbital is confined to its propagating
window of length $\xi\equiv\DCB$, evaluated at the mid-chain energy
$E=\lambda(L/2)^s$. We approximate the chain as $L/\xi$ non-overlapping blocks of length $\xi$. Each occupied block hosts $m=\lceil\nu\xi\rceil$ mutually orthogonal occupied orbitals (e.g., plane waves within the block) (see Fig.~\ref{fig:SM_DFock}(a)), so the number of occupied blocks is $\nu L/m$. We assume that $|\Psi\rangle$ is spread uniformly over all configurations compatible with this block structure. Since the blocks are independent, the number of such configurations is the product of the numbers of configurations in each occupied block, $\mathcal{N}_\xi=\binom{\xi}{m}^{\nu L/m}$, which gives
\begin{equation}
	\mathcal{N}_{\xi}=
	\begin{cases}
		\xi^{\nu L}, & \nu\xi<1,\\[2pt]
		\binom{\xi}{\nu\xi}^{L/\xi}, & \nu\xi\geq 1,
	\end{cases}
	\label{eq:Nxi}
\end{equation}
where for $\nu\xi<1$, $m=1$, so each fermion occupies its own block and can sit on any of its $\xi$ sites, while other blocks are empty. For $\nu\xi\ge 1$, all $L/\xi$ blocks are occupied, and we take $m\simeq\nu\xi$. For $\nu\xi\gg 1$, Stirling's formula gives
\begin{equation}
	\mathcal{N}_\xi\simeq\big[2\pi\xi\nu(1-\nu)\big]^{-L/2\xi}\,\nu^{-\nu L}(1-\nu)^{-(1-\nu)L}.
	\label{eq:Nxi_Stirling}
\end{equation}
In the same way, the Hilbert-space dimension is
$\ln\mathcal{D}=LS_\nu-\tfrac12\ln\!\big[2\pi L\nu(1-\nu)\big]$,
with
$S_\nu=-\nu\ln\nu-(1-\nu)\ln(1-\nu)\le\ln2$. The fractal dimension $\ln\mathcal{N}_\xi/\ln\mathcal{D}$ for $\nu\xi\gg1$ then reads
\begin{eqnarray}
	D^{\rm Fock} &=& \frac{LS_\nu-\frac{L}{2\xi}\ln\!\big[2\pi\xi\nu(1-\nu)\big]}{LS_\nu-\frac12\ln\!\big[2\pi L\nu(1-\nu)\big]} \nonumber \\
	&\simeq& 1-\frac{\ln\!\big[2\pi\xi\nu(1-\nu)\big]}{2\xi S_\nu} \nonumber \\
	&& +\,\frac{\ln\!\big[2\pi L\nu(1-\nu)\big]}{2LS_\nu}.
	\label{eq:D_full}
\end{eqnarray}
For $\xi\ll L$, we neglect the last, $\mathcal{O}(L^{-1}\ln L)$,
term. Using Stirling's formula in this way leads to a jump of $D^{\rm
  Fock}$ at $\nu\xi=1$; see the dashed lines in
Fig.~\ref{fig:SM_DFock}(b). To avoid this jump, we keep the exact
factorials, and the fractal dimension
$\ln\mathcal{N}_\xi/\ln\mathcal{D}$ reads
\begin{equation}
	D^{\rm Fock}(\xi)\simeq
	\begin{cases}
		\dfrac{\nu\ln\xi}{S_\nu}, & \nu\xi<1,\\[10pt]
		\dfrac{1}{\xi S_\nu}
		\ln\dfrac{\Gamma(\xi+1)}{\Gamma(\nu\xi+1)\,\Gamma\big((1-\nu)\xi+1\big)},
		& \nu\xi\geq 1 .
	\end{cases}
	\label{eq:D2xi}
\end{equation}
The two branches match at $\nu\xi=1$ [solid lines in Fig.~\ref{fig:SM_DFock}(b)], and $D^{\rm Fock}$ vanishes
only for $\xi=1$, i.e., when every orbital sits on a single site and
$|\Psi\rangle$ is a product state. For $\xi\gg 1/\nu$, Stirling's
formula gives, as in Eq.~\eqref{eq:D_full},
\begin{equation}
	1-D^{\rm Fock}(\xi)\simeq
	\frac{\ln\!\big[2\pi\nu(1-\nu)\xi\big]}{2\,\xi\,S_\nu}.
	\label{eq:D2asym}
\end{equation}
At half filling, $\nu=1/2$, Eq.~\eqref{eq:D2xi} reduces to
\begin{equation}
	D^{\rm Fock}(\xi)\simeq
	\begin{cases}
		\dfrac{\ln\xi}{2\ln 2}<\dfrac12, & \xi<2,\\[10pt]
		\dfrac{1}{\xi\ln2}\,
		\ln\dfrac{\Gamma(\xi+1)}{\Gamma(\xi/2+1)^2},
		& \xi\geq 2,
	\end{cases}
	\label{eq:D2xi_half}
\end{equation}
with
$1-D^{\rm Fock}\simeq\ln(\pi\xi/2)/(2\xi\ln 2)$ for $\xi\gg 2$.
For $0<s<1$, Eq.~\eqref{eq:D2xi} gives an upper bound for $D_2^{\rm Fock}$, and both tend to $1$ with increasing $L$.

\begin{figure}
	\includegraphics[width=0.8\columnwidth]{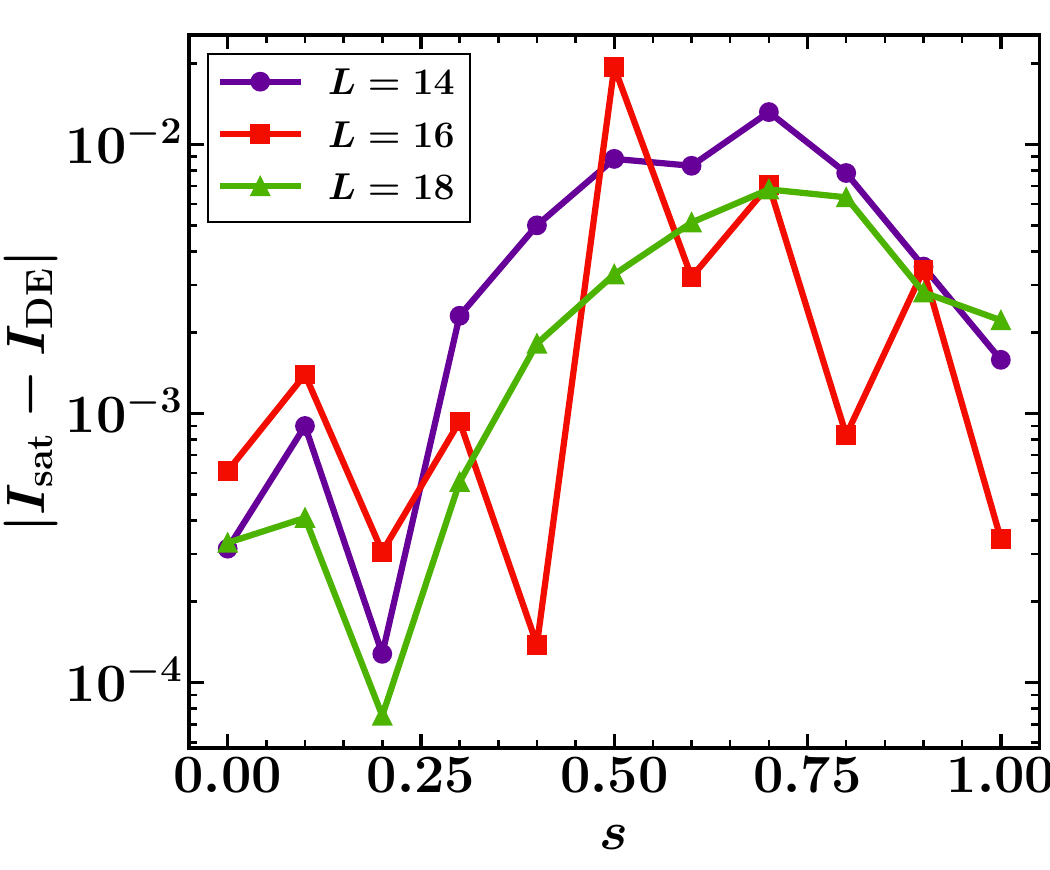}
	\caption{Difference between the saturated imbalance $\mathcal{I}_{\rm sat}$, averaged over $t\in[10^4,10^5]$, and the diagonal-ensemble value $\mathcal{I}_{\rm DE}$, Eq.~\eqref{eq:SM_IDE}, versus $s$ for $L=14$, $16$, $18$, $V=1$, $\lambda=5$, and $f=1/4$.}
	\label{fig:SM_IDE}
\end{figure}

\section{Many-body Interacting case}

\subsection{Energy of the initial domain-wall state}

For any product state in the occupation basis, the hopping term has zero expectation value, so its energy is
\begin{equation}
	E=\lambda\sum_{j=1}^{L} j^s n_j+V\sum_{j=1}^{L-1}n_jn_{j+1}.
	\label{eq:SM_Eprod}
\end{equation}
To estimate the potential term, we use
\begin{equation}
	\Sigma_A\equiv\sum_{j=1}^{A}j^s\simeq\frac{A^{1+s}}{1+s}+\mathcal{O}(A^s).
	\label{eq:SM_sum}
\end{equation}
In the N\'eel state $|0101\dots01\rangle$ no two neighboring sites are occupied, so the interaction term vanishes and
\begin{equation}
	E_{\rm N}=\lambda\,2^s\,\Sigma_{L/2}\simeq\frac{\lambda L^{1+s}}{2(1+s)}.
	\label{eq:SM_ENeel}
\end{equation}
We take the $N=L/2$ particles on the sites $fL<j\le(f+1/2)L$, with $0\le f\le1/2$.
The $L/2-1$ occupied neighboring pairs give the interaction energy $V(L/2-1)\simeq VL/2$, and the potential energy is $\lambda(\Sigma_{(f+1/2)L}-\Sigma_{fL})$.
Using Eqs.~\eqref{eq:SM_sum} and \eqref{eq:SM_ENeel}, we get
\begin{eqnarray}
	E_{\rm DW}(f) &\simeq& \frac{VL}{2}+\frac{\lambda L^{1+s}}{1+s}\Big[\big(f+\tfrac12\big)^{1+s}-f^{1+s}\Big] \nonumber \\
	&=& \frac{VL}{2}+2E_{\rm N}\Big[\big(f+\tfrac12\big)^{1+s}-f^{1+s}\Big].
	\label{eq:SM_EDW}
\end{eqnarray}
The energy grows as the block moves to the right.
For $f=0$, $E_{\rm DW}=VL/2+2^{-s}E_{\rm N}$, and the state lies close to the lower edge of the spectrum, except for very small $s$, where the potential is almost flat.
For $f=1/2$, $E_{\rm DW}=VL/2+(2-2^{-s})E_{\rm N}$, close to the upper edge.
Thus, $f$ tunes the energy of the initial state.

We can choose $f$ such that $E_{\rm DW}(f)\simeq E_{\rm N}$, so that the domain-wall and N\'eel states have approximately the same energy but completely different spatial structures. This gives
\begin{equation}
	\big(f+\tfrac12\big)^{1+s}-f^{1+s}=\frac12-\frac{V(1+s)}{2\lambda L^s}.
	\label{eq:SM_fcond}
\end{equation}
For large $L$, the solution goes from $f\approx0.15$ for $s\ll1$ to $f=1/4$ for $s=1$.
For simplicity, we use $f=1/4$ for all $s$, which places the initial state in the bulk of the spectrum.

\subsection{Equilibration of the imbalance}

To check that the saturation values $\mathcal{I}_{\rm sat}$ in the
main text are equilibrium values, we compare them with the diagonal
ensemble.  Writing the initial domain-wall state as
$|\psi_0\rangle=\sum_n c_n|n\rangle$ in the eigenbasis of the
Hamiltonian, the infinite-time average of the imbalance is
\begin{equation}
	\mathcal{I}_{\rm DE}=\sum_n |c_n|^2\,\langle n|\mathcal{I}|n\rangle,
	\qquad c_n=\langle n|\psi_0\rangle,
	\label{eq:SM_IDE}
\end{equation}
since the off-diagonal terms dephase at long times.
Figure~\ref{fig:SM_IDE} shows the difference $|\mathcal{I}_{\rm sat}-\mathcal{I}_{\rm DE}|$, where $\mathcal{I}_{\rm sat}$ is averaged over $t\in[10^4,10^5]$.
For all values of $s$, the difference remains negligible compared with $\mathcal{I}_{\rm sat}$ itself.
Thus, the imbalance has equilibrated at the times we use, and the finite values of $\mathcal{I}_{\rm sat}$ at large $s$ are not due to slow transients.